\documentclass[aps,prb,twocolumn,superscriptaddress,nofootinbib]{revtex4-2}

\usepackage{amsmath,amssymb}
\usepackage{graphicx}
\usepackage{upgreek}
\usepackage[colorlinks=true,allcolors=blue]{hyperref}

\providecommand{\ket}[1]{|#1\rangle}
\providecommand{\bra}[1]{\langle#1|}
\newcommand{\heff}{h_{\mathrm{eff}}}
\newcommand{\Tr}{\mathrm{Tr}}
\renewcommand{\Im}{\mathrm{Im}}

\begin{document}

\title{Tunneling spectroscopy of proximitized metal phthalocyanines from nonequilibrium Green's functions}

\author{Oscar Moreno Segura}
\email{oscar.a.morenosegura@jyu.fi}
\affiliation{Department of Physics, Nanoscience Center, University of Jyv\"askyl\"a, Jyv\"askyl\"a, Finland}
\author{Riku Tuovinen}
\email{riku.m.s.tuovinen@jyu.fi}
\affiliation{Department of Physics, Nanoscience Center, University of Jyv\"askyl\"a, Jyv\"askyl\"a, Finland}

\begin{abstract}
Magnetic molecules on superconductors provide a chemically tunable setting for the interplay of local magnetic moments and Cooper pairing, which scanning tunneling spectroscopy resolves at the single-molecule level. We study the metal phthalocyanines ZnPc, CoPc, FePc, and MnPc, and analyze how their low-energy differential conductance and tunneling maps respond to a proximity-induced superconducting pair potential, the tunneling rate, and temperature. Transport Hamiltonians are constructed from density-functional theory and maximally localized Wannier functions (MLWF). For normal-metal electrodes in the wide-band limit, the Kadanoff-Baym equations are solved in closed form, and their stationary limit yields a Landauer-B\"uttiker current resolved in electron and hole channels. In the biorthogonal eigenbasis of the effective non-Hermitian Hamiltonian, the energy integrals reduce to Matsubara sums expressed by digamma functions. This derivation underlies the WannierSTM code. Applying it to the four molecules, we demonstrate that a reduced basis of MLWF captures their frontier electronic structure and that, with a local pair potential, the low-energy resonances of MnPc are nearly insensitive to pairing, whereas those of ZnPc are shifted as expected for a nonmagnetic molecule.
\end{abstract}


\maketitle

\section{Introduction}\label{sec:intro}

Scanning tunneling microscopy and spectroscopy (STM/STS) give access to the electronic structure of surfaces, adsorbed atoms, and molecules with atomic spatial resolution and, at low temperatures, sub-meV energy resolution~\cite{Binnig1987,Wiesendanger1994}. They have become central characterization tools for quantum materials, including candidate platforms for spintronics, molecular spin qubits, and topological superconductivity~\cite{Yin2021,Jack2021}. Since the tip, the probed nanostructure, and the substrate form an open and voltage-biased junction, the interpretation of the measured differential conductance $d I/d V$ is inherently a quantum-transport problem. Beyond characterization, the STM has itself become a platform for quantum technologies: Combined with electron spin resonance, it enables coherent control of individual spins on surfaces~\cite{Baumann2015, Yang2019}.

A magnetic impurity in contact with an $s$-wave superconductor locally breaks time-reversal symmetry and binds Yu-Shiba-Rusinov (YSR) states inside the superconducting gap~\cite{Yu1965, Shiba1968, Rusinov1969, Balatsky2006}. These states are resolved in STS as pairs of subgap resonances~\cite{Yazdani1997, Ji2008, Ruby2015, Heinrich2018}. Magnetic molecules offer chemical control over the impurity spin and its coupling to the substrate. Metal phthalocyanines (MPc) are a prototypical family: for manganese phthalocyanine on Pb(111), the competition between Kondo screening and superconducting pairing produces a quantum phase transition that depends on the adsorption site~\cite{Franke2011, Bauer2013, Hatter2015}, and cobalt phthalocyanine on NbSe$_2$ forms coupled YSR states in molecular dimers~\cite{Kezilebieke2018}; see also Refs.~\cite{Farinacci2018, RubioVerdu2021}. Along the series ZnPc ($S=0$), CoPc ($S=1/2$), FePc ($S=1$), and MnPc ($S=3/2$), the molecular spin changes while the ligand framework stays the same. This motivates the questions addressed here: how do the tunneling spectra of this series respond to a superconducting pair potential, to the tunneling rate, and to temperature, and how are these features described by a first-principles single-particle description.

The nonequilibrium Green's function (NEGF) formalism provides a systematic route from the Kadanoff-Baym equations~\cite{KadanoffBaym1962, Keldysh1965, StefanucciVanLeeuwen2025, HaugJauho2008} to the Meir-Wingreen~\cite{MeirWingreen1992, Jauho1994} and Landauer-B\"uttiker~\cite{Landauer1957, Buttiker1986} formulas for the current through a nanoscale junction~\cite{Ridley2022}. For noninteracting electrons and electrodes in the wide-band limit, the Kadanoff-Baym equations can be solved in closed form at all times~\cite{StefanucciAlmbladh2004, Perfetto2008, Tuovinen2013, Tuovinen2014, Ridley2015, Ridley2017}, also in the presence of superconducting pairing~\cite{Stefanucci2010, Tuovinen2016, Tuovinen2019}. On the electronic-structure side, density-functional theory (DFT) combined with maximally localized Wannier functions (MLWFs) yields compact tight-binding Hamiltonians that retain the orbital and spin character of the underlying material~\cite{Souza2001, Marzari2012, Mostofi2008, Marrazzo2024}. The WannierSTM code~\cite{MorenoSegura2026} combines these two ingredients with a Nambu-spinor description of superconductivity to evaluate current-voltage characteristics, differential conductance, and STM maps.

This paper accompanies Ref.~\cite{MorenoSegura2026} and has two purposes. First, we give the derivation of the transport equations implemented in WannierSTM, starting from the Kadanoff-Baym equations and ending with a closed expression for the stationary current in which all energy integrals are performed analytically (Section~\ref{sec:method}). Second, we apply the method to the MPc series introduced above (Section~\ref{sec:results}). The description is applicable to a quadratic (mean-field) Hamiltonian, an induced superconducting pair potential entering as a parameter, and normal-metal electrodes in the wide-band limit. We conclude in Section~\ref{sec:conclusion}.

\section{Model and method}\label{sec:method}

We derive the stationary tunneling current from the Kadanoff-Baym equations for a quadratic Hamiltonian in the Nambu representation, coupled to normal-metal electrodes in the wide-band limit. Units with $\hbar=e=1$ are used throughout.

\subsection{Hamiltonian in the Nambu representation}\label{sec:model}

\begin{figure}[t]
    \centering
    \includegraphics[width=\columnwidth]{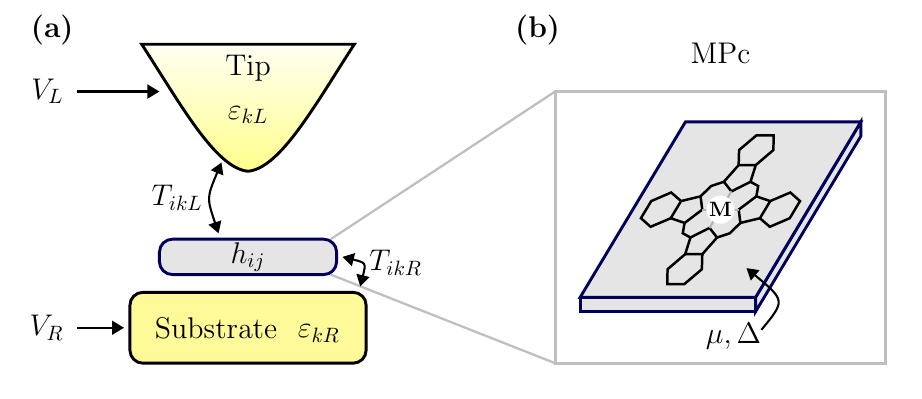}
    \caption{(a) Schematic of the transport setup. (b) Close-up of the metal-phthalocyanine molecule in proximity to a bulk $s$-wave superconductor.}
    \label{fig:schematic}
\end{figure}

The junction consists of a central region $C$ (the molecule in proximity to an $s$-wave superconductor) coupled to two normal-metal electrodes $\alpha\in\{L,R\}$, which represent the STM tip and the substrate~\cite{MorenoSegura2026}, see Fig.~\ref{fig:schematic}. The Hamiltonian is quadratic,
\begin{align}\label{eq:H}
\hat{H} &= \sum_{ij,\sigma\sigma'} h_{ij,\sigma\sigma'}\hat{c}^\dagger_{i\sigma}\hat{c}_{j\sigma'}
+ \Delta\sum_i\left(\hat{c}_{i\uparrow}\hat{c}_{i\downarrow}+\mathrm{h.c.}\right) \nonumber\\
&\quad + \sum_{k\alpha\sigma}\varepsilon_{k\alpha}\hat{c}^\dagger_{k\alpha\sigma}\hat{c}_{k\alpha\sigma}
+ \sum_{ik\alpha\sigma}\left(T_{ik\alpha}\hat{c}^\dagger_{i\sigma}\hat{c}_{k\alpha\sigma}+\mathrm{h.c.}\right),
\end{align}
where $h_{ij,\sigma\sigma'}$ are the matrix elements of the single-particle Hamiltonian of the central region in a localized (Wannier) basis, $\Delta$ is an induced $s$-wave pair potential, $\varepsilon_{k\alpha}$ is the dispersion of electrode $\alpha$, and $T_{ik\alpha}$ are the tunneling amplitudes. Electron-electron interactions enter only at the mean-field level, through the DFT origin of $h$ and through $\Delta$.

Introducing the Nambu spinor $\hat{\Psi}_x=(\hat{c}_{x\uparrow},\hat{c}^\dagger_{x\downarrow},\hat{c}_{x\downarrow},\hat{c}^\dagger_{x\uparrow})^{T}$ for the states $x$ of the central region and the electrodes, Eq.~\eqref{eq:H} becomes (up to an irrelevant constant)
\begin{align}\label{eq:HNambu}
\hat{H} &= \frac12 \sum_{ij}\hat{\Psi}^\dagger_i h_{ij}\hat{\Psi}_j
+\frac12\sum_{k\alpha}\varepsilon_{k\alpha}\hat{\Psi}^\dagger_{k\alpha}\tau\hat{\Psi}_{k\alpha}\nonumber\\
&+\frac12\sum_{ik\alpha}\left(T_{ik\alpha}\hat{\Psi}^\dagger_i\tau\hat{\Psi}_{k\alpha}+\mathrm{h.c.}\right),
\end{align}
where $\tau\equiv\mathrm{diag}(1,-1,1,-1)$ assigns opposite signs to the electron and hole components of the spinor, i.e., it is the Pauli $z$-matrix in each $2\times2$ particle-hole block, and
\begin{equation}\label{eq:hNambu}
h_{ij}=
\begin{pmatrix}
h_{ij,\uparrow\uparrow} & -\Delta\delta_{ij} & h_{ij,\uparrow\downarrow} & 0\\
-\Delta\delta_{ij} & -h^*_{ij,\downarrow\downarrow} & 0 & -h^*_{ij,\downarrow\uparrow}\\
h_{ij,\downarrow\uparrow} & 0 & h_{ij,\downarrow\downarrow} & \Delta\delta_{ij}\\
0 & -h^*_{ij,\uparrow\downarrow} & \Delta\delta_{ij} & -h^*_{ij,\uparrow\uparrow}
\end{pmatrix}.
\end{equation}
The full matrix $h$ is therefore expressed in the combined orbital and Nambu~$\otimes$~spin basis and has dimension $4N$, where $N$ is the number of Wannier orbitals. Since the hole blocks of Eq.~\eqref{eq:hNambu} contain $-h$, the zero of energy is fixed: all single-particle energies are measured from the equilibrium chemical potential $\mu$, which is absorbed in the diagonal of $h_{ij,\sigma\sigma}$. The spinor counts every degree of freedom twice, which is compensated by the prefactors $1/2$ in Eq.~\eqref{eq:HNambu}.

The first and third components of the spinor are electron-like, and the second and fourth are hole-like. We denote by $P_e=\mathrm{diag}(1,0,1,0)$ and $P_h=\mathrm{diag}(0,1,0,1)$ the corresponding projectors and by $s_e=+1$, $s_h=-1$ the associated signs. A bias voltage $V_\alpha$ shifts the electrode levels as $\varepsilon_{k\alpha}\to\varepsilon_{k\alpha}+V_\alpha$, i.e., by $V_\alpha\tau$ in Nambu space: the electron and hole sectors of one electrode are shifted in opposite directions. Each electrode therefore acts as two independent channels $a=(\alpha,\nu)$ with $\nu\in\{e,h\}$ and effective bias $V_a = s_\nu V_\alpha$.

The superconductor itself is not modeled explicitly: it enters Eq.~\eqref{eq:H} only through the static pair potential $\Delta$ in the central region. This is motivated by the proximity effect. When a superconductor with gap $\Delta_S$ is tunnel-coupled to the molecule with rate $\Gamma_S$, its influence at energies well below the gap, $|\omega|\ll\Delta_S$, reduces to a local and energy-independent pair potential of magnitude $\Gamma_S/2$ on the orbitals in contact with it~\cite{MartinRodero2011, Meng2009}. We adopt this effective description and treat $\Delta$ as a parameter, and our results are to be interpreted within this effective description of the superconductor.

\subsection{Kadanoff-Baym equations and embedding}\label{sec:kbe}

The central object is the contour-ordered Green's function of the central region,
\begin{equation}\label{eq:G}
G_{ij}(z,z')=-i\left\langle\mathcal{T}_\gamma\left[\hat{\Psi}_i(z)\otimes\hat{\Psi}^\dagger_j(z')\right]\right\rangle,
\end{equation}
with $z,z'$ on the Konstantinov-Perel' contour $\gamma$~\cite{StefanucciVanLeeuwen2025}. Like $h$, the Green's function and the self-energies introduced below are $4N\times4N$ matrices. We adopt the partition-free preparation~\cite{Cini1980, StefanucciAlmbladh2004, Ridley2018}: for times $t<t_0$ the contacted junction is in thermal equilibrium at inverse temperature $\upbeta$, and the bias is switched on at $t_0$. Projecting the equation of motion onto the central region gives~\cite{Ridley2022}
\begin{equation}\label{eq:eom}
\left[i\frac{d}{d z}-h\right]G(z,z')=\delta(z,z')+\int_\gamma d\bar z \Sigma(z,\bar z)G(\bar z,z'),
\end{equation}
where $\Sigma=\sum_\alpha\Sigma_\alpha$ is the embedding self-energy, $\Sigma_{\alpha,ij}(z,z')=\sum_k T_{ik\alpha}\tau g_{k\alpha}(z,z') \tau T^{*}_{jk\alpha}$, and $g_{k\alpha}$ is the Green's function of the isolated electrode. Since the Hamiltonian is quadratic, there is no many-body self-energy, and Eq.~\eqref{eq:eom} is exact.

In the wide-band limit approximation, the level-width matrix $\Gamma_{\alpha,ij}=2\pi\sum_k T_{ik\alpha}\delta(\omega-\varepsilon_{k\alpha})T^{*}_{jk\alpha}$ is taken to be independent of $\omega$~\cite{Covito2018}. It is diagonal in the Nambu index, so that it separates into channel contributions $\Gamma_a=P_\nu\Gamma_\alpha P_\nu$ with $\sum_a\Gamma_a=\sum_\alpha\Gamma_\alpha\equiv\Gamma$. The retarded embedding self-energy becomes local in time, and the lesser one carries the channel bias:
\begin{align}
\Sigma^{\mathrm R}(t,t') &= -\frac{i}{2}\Gamma \delta(t-t'),\label{eq:SigmaR}\\
\Sigma^{<}_a(t,t') &= i \Gamma_a\int\frac{d\omega}{2\pi}f(\omega) e^{-i(\omega+V_a)(t-t')},\label{eq:SigmaL}
\end{align}
with the Fermi function $f(\omega)=(e^{\upbeta \omega}+1)^{-1}$. Applying the Langreth rules~\cite{Langreth1976} to Eq.~\eqref{eq:eom} and inserting Eq.~\eqref{eq:SigmaR}, the Kadanoff-Baym equation for the lesser Green's function reads
\begin{equation}\label{eq:kbe}
\left[i\frac{d}{d t}-\heff\right]G^{<}(t,t')=\left[\Sigma^{<}\cdot G^{\mathrm A}+\Sigma^{\rceil}\star G^{\lceil}\right](t,t'),
\end{equation}
where $\cdot$ and $\star$ denote convolutions along the real and imaginary tracks of the contour~\cite{StefanucciVanLeeuwen2025}, respectively, and
\begin{equation}\label{eq:heff}
\heff = h-\frac{i}{2}\Gamma
\end{equation}
is the effective non-Hermitian Hamiltonian of the embedded central region. The retarded and advanced Green's functions follow directly, $G^{\mathrm R}(t,t')=-i\theta(t-t')e^{-i\heff(t-t')}$ and $G^{\mathrm A}(t,t')=[G^{\mathrm R}(t',t)]^\dagger$. The mixed components ($\rceil,\lceil$) carry information on the initial preparation of the system in a partition-free setup~\cite{Tuovinen2013}.

\subsection{Closed solution and the stationary state}\label{sec:solution}

Equation~\eqref{eq:kbe} and its adjoint can be integrated analytically in the two-time plane~\cite{Tuovinen2013, Tuovinen2014, Ridley2022}. For a bias that is constant after $t_0$, the solution is
\begin{equation}\label{eq:Glss}
G^{<}(t,t')=i\sum_a\int\frac{d\omega}{2\pi}f(\omega) S_a(t;\omega) \Gamma_a S^\dagger_a(t';\omega),
\end{equation}
with
\begin{align}\label{eq:S}
S_a(t;\omega)&=e^{-i(\omega+V_a)(t-t_0)} G^{\mathrm R}(\omega+V_a)\nonumber\\
&\quad+e^{-i\heff(t-t_0)}\left[G^{\mathrm R}(\omega)-G^{\mathrm R}(\omega+V_a)\right],
\end{align}
and $G^{\mathrm R}(\omega)=(\omega-\heff)^{-1}$. The restriction to a constant bias is made here for simplicity. For an arbitrary time dependence $V_\alpha(t)$, the bias enters through the phase $\psi_a(t,t')=\int_{t'}^{t}d\bar{t} V_a(\bar{t})$ with $V_a(t)=s_\nu V_\alpha(t)$, and the solution retains the form of Eq.~\eqref{eq:Glss} with a correspondingly generalized $S_a$~\cite{Ridley2022}. The second term of Eq.~\eqref{eq:S} contains the entire dependence on the initial state and on the switch-on. It decays as $e^{\Im (\epsilon_j)(t-t_0)}$, where $\epsilon_j$ are the eigenvalues of $\heff$. A unique stationary state is therefore reached when $\Im \epsilon_j<0$ for all $j$, which holds for a positive-definite $\Gamma$, i.e., when every state of the central region has a finite tunneling rate to the electrodes (no bound states).

In the stationary limit, $t-t_0 \gg |\Im \epsilon_j|^{-1}$, the second term of Eq. \eqref{eq:S} has decayed. The lesser Green's function~\eqref{eq:Glss} then depends on the time difference $t-t'$ only, and its Fourier transform is
\begin{align}\label{eq:GlssW}
G^{<}(\omega) & = i\sum_a f_a(\omega) G^{\mathrm R}(\omega)\Gamma_a G^{\mathrm A}(\omega) \nonumber \\
& = G^{\mathrm R}(\omega)\Sigma^{<}(\omega)G^{\mathrm A}(\omega),
\end{align}
where $f_a(\omega)\equiv f(\omega-V_a)$. Equation~\eqref{eq:GlssW} is the stationary relation for noninteracting systems~\cite{HaugJauho2008}, which emerges as the long-time limit of the closed solution, independently of how the junction was prepared~\cite{StefanucciAlmbladh2004, Ridley2018}.

\subsection{From Meir-Wingreen to Landauer-B\"uttiker}\label{sec:current}

The rate at which particles enter the central region from channel $a$ follows from the equation of motion for the channel occupation~\cite{MeirWingreen1992, Jauho1994, Ridley2022}. In the stationary state, the associated Meir-Wingreen formula reads
\begin{equation}\label{eq:MW}
J_a = i \! \int \! \frac{d\omega}{2\pi}\Tr\left\{\Gamma_a \! \left[G^{<}(\omega)+f_a(\omega)\left(G^{\mathrm R}(\omega)-G^{\mathrm A}(\omega)\right)\right]\right\}.
\end{equation}
Since $h$ is Hermitian, $G^{\mathrm R}-G^{\mathrm A}=-i G^{\mathrm R}\Gamma G^{\mathrm A}$. Together with Eq.~\eqref{eq:GlssW} this gives the multi-channel Landauer-B\"uttiker formula
\begin{align}
J_a&=\sum_b\int\frac{d\omega}{2\pi}\left[f_a(\omega)-f_b(\omega)\right]\mathcal{T}_{ab}(\omega),\label{eq:LBchannel}\\
\mathcal{T}_{ab}(\omega)&=\Tr\left[\Gamma_a G^{\mathrm R}(\omega)\Gamma_b G^{\mathrm A}(\omega)\right].\label{eq:Tab}
\end{align}
An electron-like quasiparticle entering from electrode $\alpha$ adds one electron to the central region, and a hole-like one removes one. Accounting for the double counting of the Nambu representation, the particle current from electrode $\alpha$ into the central region is
\begin{equation}\label{eq:I}
I_\alpha=\frac12\sum_{\nu=e,h}s_\nu J_{(\alpha,\nu)} .
\end{equation}
Restoring units, the prefactor $1/2\pi$ in Eq.~\eqref{eq:LBchannel} corresponds to $e/h$ (in this context, the elementary charge and the Planck constant). The terms in Eq.~\eqref{eq:LBchannel} have a direct interpretation~\cite{Blonder1982}:
\begin{itemize}
\item $b=(\beta,\nu)$ with $\beta\neq\alpha$ is normal transmission. (We note in passing that the slanted $\beta$ is a lead index, while the upright $\upbeta$ denotes the inverse temperature.)
\item $b=(\alpha,\bar\nu)$ is local Andreev reflection, in which an electron from electrode $\alpha$ is returned as a hole and the transport window is set by $f(\omega-V_\alpha)-f(\omega+V_\alpha)$. (Here $\bar\nu$ denotes the `opposite' of $\nu$.)
\item $b=(\beta,\bar\nu)$ with $\beta\neq\alpha$ is crossed Andreev reflection.
\end{itemize}
For $\Delta=0$ the electron and hole sectors decouple, $\mathcal{T}_{(\alpha,\nu),(\beta,\bar\nu)}=0$, and Eq.~\eqref{eq:I} reduces to the standard two-terminal Landauer-B\"uttiker formula summed over spin.

\subsection{Analytic evaluation of the energy integrals}\label{sec:eval}

A direct evaluation of Eq.~\eqref{eq:LBchannel} requires a matrix inversion at every point of an energy grid that must resolve the narrowest resonance. This is avoided in two steps as follows.

The effective Hamiltonian~\eqref{eq:heff} is non-Hermitian, with right and left eigenvectors
\begin{equation}\label{eq:eig}
\heff\ket{\chi^{R}_j}=\epsilon_j\ket{\chi^{R}_j},\qquad \bra{\chi^{L}_j}\heff=\epsilon_j\bra{\chi^{L}_j},
\end{equation}
which we normalize as $\langle\chi^{L}_j|\chi^{R}_k\rangle=\delta_{jk}$. Then $G^{\mathrm R}(\omega)=\sum_j\ket{\chi^{R}_j}\bra{\chi^{L}_j}/(\omega-\epsilon_j)$, $G^{\mathrm A}(\omega)=[G^{\mathrm R}(\omega)]^\dagger$, and the transmission function~\eqref{eq:Tab} becomes
\begin{equation}\label{eq:Tabeig}
\mathcal{T}_{ab}(\omega)=\sum_{jk}\frac{\mathcal R^{a}_{kj} \mathcal L^{b}_{jk}}{(\omega-\epsilon_j)(\omega-\epsilon^{*}_k)},
\end{equation}
with the frequency-independent matrix elements $\mathcal R^{a}_{kj}\equiv\bra{\chi^{R}_k}\Gamma_a\ket{\chi^{R}_j}$ and $\mathcal L^{b}_{jk}\equiv\bra{\chi^{L}_j}\Gamma_b\ket{\chi^{L}_k}$. The spectral function follows from the same decomposition $A(\omega)=-\pi^{-1}\Im\Tr[G^{\mathrm{R}}(\omega)]=-\pi^{-1} \Im \sum_j(\omega-\epsilon_j)^{-1}$.

What remains are scalar integrals of the type
\begin{equation}\label{eq:Kdef}
\mathcal K_{jk}(V)=\int_{-\infty}^{\infty}\frac{f(\omega-V) d\omega }{(\omega-\epsilon_j)(\omega-\epsilon^{*}_k)},
\end{equation}
with $\Im \epsilon_j<0$ and $\Im \epsilon^{*}_k>0$. The integrand decays as $\omega^{-2}$, so the contour can be closed in the upper half-plane. There it has a simple pole at $\epsilon^{*}_k$ and the poles of the Fermi function at the Matsubara frequencies, $\omega=V+i\omega_n$ with $\omega_n=(2n+1)\pi/\upbeta$ and $n\geq0$, each with residue $-1/\upbeta$. This gives
\begin{align}\label{eq:Kres}
\mathcal K_{jk}(V) & = \frac{ 2\pi i f(\epsilon^{*}_k-V)}{\epsilon^{*}_k-\epsilon_j} \nonumber \\ 
& - \frac{2\pi i}{\upbeta} \sum_{n=0}^{\infty}\frac{1}{(V+i\omega_n-\epsilon_j)(V+i\omega_n-\epsilon^{*}_k)}.
\end{align}
After a partial-fraction decomposition~\cite{Tuovinen2019}, the second term of Eq.~\eqref{eq:Kres}, i.e., the Matsubara sum is expressed by digamma functions $\psi$, resulting in
\begin{align}\label{eq:Kres_inter}
\mathcal K_{jk}(V) & = \frac{1}{\epsilon^{*}_k-\epsilon_j}\left\{ \frac{2\pi i}{e^{\upbeta(\epsilon^*_k-V)}+1} \right.\nonumber \\
& + \left. \psi \left(\frac12-\frac{\upbeta(\epsilon^{*}_k-V)}{2\pi i}\right) - \psi\left(\frac12-\frac{\upbeta(\epsilon_j-V)}{2\pi i}\right)\right\},
\end{align}
then using the reflection identity $\psi(1-z)-\psi(z)=\pi \cot(\pi z)$~\cite{Olver2010}, expressing the Fermi function in terms of the hyperbolic tangent, and applying trigonometric identities, we combine the Fermi-function term with the first digamma term to obtain
\begin{align}\label{eq:K}
\mathcal K_{jk}(V)&=\frac{i\pi+\mathcal F_{jk}(V)}{\epsilon^{*}_k-\epsilon_j},\\
\mathcal F_{jk}(V)&=\psi \left(\frac12+\frac{\upbeta(\epsilon^{*}_k-V)}{2\pi i}\right)-\psi\left(\frac12-\frac{\upbeta(\epsilon_j-V)}{2\pi i}\right).\label{eq:F}
\end{align}
This result is exact, since the Matsubara series is summed in closed form. It is also numerically well behaving: for a positive-definite $\Gamma$, $\Im \epsilon_j<0$, so that both digamma arguments have real parts larger than $1/2$, away from the poles of $\psi$, and the denominator $\epsilon^{*}_k-\epsilon_j$ cannot vanish.

Inserting Eqs.~\eqref{eq:Tabeig} and \eqref{eq:K} into Eqs.~\eqref{eq:LBchannel} and \eqref{eq:I}, the constant $i\pi$ cancels in the difference of Fermi functions, and the stationary current is
\begin{equation}\label{eq:Ifinal}
I_\alpha=\frac{1}{4\pi}\sum_{\nu}s_\nu\sum_b\sum_{jk}\mathcal R^{(\alpha,\nu)}_{kj} \mathcal L^{b}_{jk} \frac{\mathcal F_{jk}(V_{(\alpha,\nu)})-\mathcal F_{jk}(V_b)}{\epsilon^{*}_k-\epsilon_j}.
\end{equation}
This is the expression evaluated in WannierSTM~\cite{MorenoSegura2026, Tuovinen2019, TuovinenThesis2016}. The differential conductance is obtained from Eq.~\eqref{eq:Ifinal} by numerical differentiation. It would also be possible to implement an analytic expression, since $d F_{jk}/d V$ is given by trigamma functions~\cite{Olver2010}. Replacing numerical energy integration by closed-form expressions in terms of digamma functions was addressed already by~\citet{Jauho1994}.

For a fixed tip position, $\heff$ is diagonalized once, at a cost $\mathcal{O}[(4N)^3]$. Each bias point then requires $\mathcal{O}[(4N)^2]$ evaluations of the digamma function~\cite{Virtanen2020}, with no energy grid and hence no dependence on the sharpness of the resonances. A direct evaluation of Eq.~\eqref{eq:LBchannel} on $N_\omega$ energy points scales as $\mathcal{O}[N_\omega(4N)^3]$ instead. In STM maps the tip position changes $\Gamma_L$ and hence $\heff$, so that one diagonalization per distinct tip configuration is needed~\cite{MorenoSegura2026}.

\section{Metal phthalocyanines}\label{sec:results}

In this section, we apply our framework to the metal-phthalocyanine series discussed in Sec.~\ref{sec:intro}: ZnPc, CoPc, FePc, and MnPc. These molecules share the same ligand but differ in their ground-state spin configurations. In particular, CoPc and MnPc have been shown to host YSR states when adsorbed on superconducting substrates~\cite{Kezilebieke2018, kezilebieke2019observation}, making these systems of interest for studying the interplay between molecular magnetism and superconductivity.

We first compare the gas-phase electronic structures of the four molecules. The contributions of the ligand $p_z$ and metal $d$ orbitals to the frontier molecular states guide our selection of Wannier functions for the transport model. We then examine the normal-state differential conductance as a function of bias and chemical potential to assess how the model's energy levels appear in the conductance spectra. Next, we introduce a finite pair potential and examine its effect on spin-resolved transport within the mean-field approximation. Finally, we present scanning-probe maps, i.e., the tunneling current recorded at a fixed bias and constant height as the tip is scanned laterally over the molecule.

\subsection{Molecular models}\label{sec:models}

\begin{figure}[t]
    \centering
    \includegraphics[width=\columnwidth]{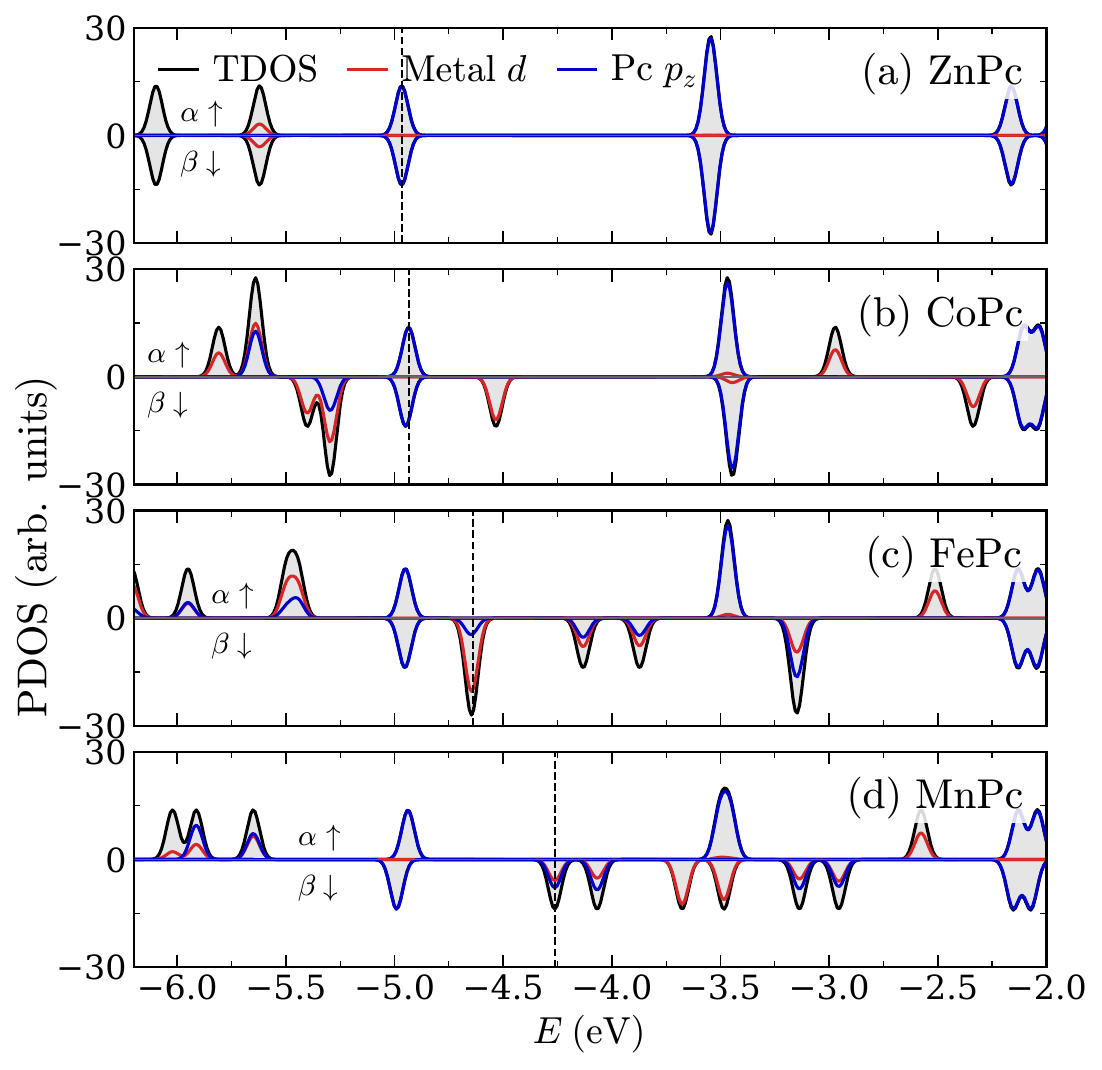}
    \caption{Total and projected density of states of the MPc molecules. Vertical dashed lines in each panel mark the energy of the highest occupied molecular orbital.}
    \label{fig:PDOS}
\end{figure}

In order to study the electronic transport in these molecules, we first performed spin-polarized DFT calculations using Quantum ESPRESSO~\cite{Giannozzi2017}, followed by the construction of MLWF representation using Wannier90~\cite{Mostofi2008} to obtain the transport Hamiltonian. To model isolated molecules, we used a supercell of dimensions $36 \times 36 \times 20$ Å$^3$, considering only the Gamma point ($\mathbf{k}$=0) in the Brillouin zone. The ground-state configurations were obtained using the Perdew–Burke–Ernzerhof (PBE) exchange–correlation functional within the generalized gradient approximation~\cite{PBE1996}, and an electronic self-consistency convergence threshold of $10^{-7}$~eV. In Fig.~\ref{fig:PDOS}, we show the spin-resolved total and projected density of states of the four MPc molecules. The spin-up and spin-down spectra reflect the different ground-state configurations. The orbital projections show that the frontier states derive most of their weight from the ligand $p_z$ and metal $d$ orbitals. Some frontier states have substantial contributions from both, while others are almost entirely ligand $p_z$ or metal $d$ in character. This orbital composition motivates our choice for constructing the Wannier basis of the reduced transport model. The MLWF representation was then constructed by projecting onto the $p_z$ orbitals of the 32 C and 8 N atoms and the $d$ orbitals of the central metal atom, which gives $N=45$ Wannier functions per spin. For the transport calculations, this corresponds to a Nambu~$\otimes$~spin dimension of $4N=180$.

In the following, we examine the correspondence between the peaks in the normal-state differential conductance and the molecular energy levels obtained from DFT as well as the dependence of these peaks on the chemical potential. For both normal-state and superconducting calculations, the coupling matrices $\Gamma_L$ and $\Gamma_R$ are defined as diagonal matrices whose elements are proportional to the tunneling rate $|\Gamma|$. Within this approximation, the tip couples to all orbitals in the central region. For the substrate, coupling to all molecular orbitals is the expected configuration since the molecule is adsorbed on its surface in the experiment.

\subsection{Normal-state spectra}\label{sec:normal}

\begin{figure*}[t]
    \centering
    \includegraphics[width=0.9\textwidth]{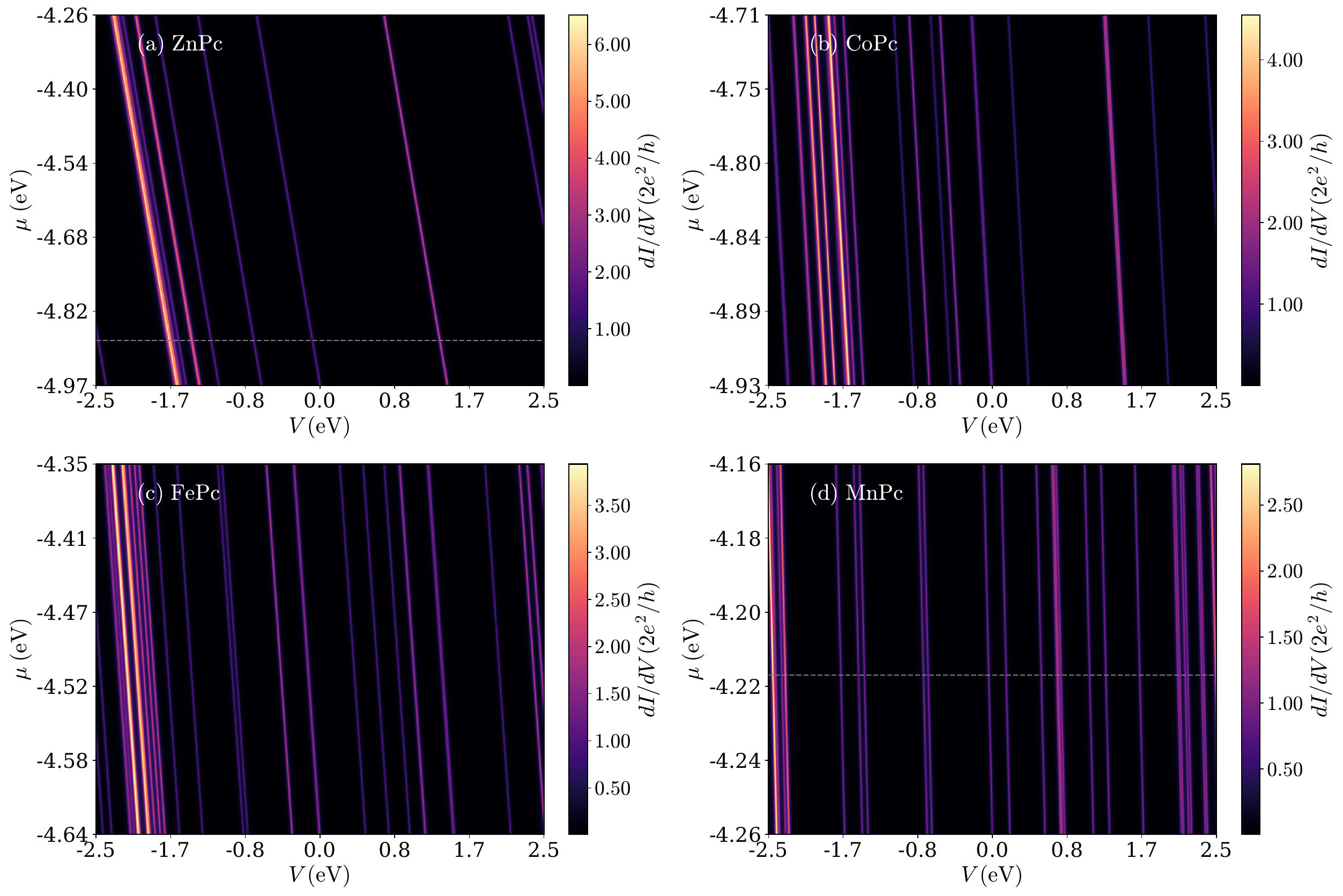}
    \caption{Differential conductance as a function of chemical potential $\mu$ and voltage bias $V$ of different MPcs molecules. Horizontal lines in panels (a) and (d) refers to $\mu$ values used in Fig.~\ref{fig:deltas}. $|\Gamma|=0.01$ eV.}
    \label{fig:didv}
\end{figure*}

We first investigate the capabilities of the chosen minimal representation by examining the normal-state transport characteristics obtained from $h_{\mathrm{eff}}$ for each molecule. To this end, we calculated the electric current over a bias voltage range of $\pm 2.5$~V, varying the chemical potential $\mu$ from approximately the midpoint of the energy gap between the highest occupied molecular orbital (HOMO) and the lowest unoccupied molecular orbital (LUMO) to a value $0.8$~meV above the HOMO energy. Here, the HOMO is defined as the highest-energy occupied orbital, regardless of whether it is singly occupied (spin-up or spin-down) or doubly occupied. Figure~\ref{fig:didv} shows the differential conductance for the MPc molecules using $|\Gamma|=0.01$~eV. We observe that as $\mu$ is lowered toward the HOMO, some energy levels approach zero bias, while others move away from it. Since $\mu$ remains above the HOMO energy throughout the considered range, the levels approaching zero bias correspond to occupied states (negative bias), while those moving away correspond to unoccupied excited states (positive bias). Apart from this rigid shift, the spectra are mostly insensitive to the position of $\mu$, as long as it lies within the HOMO-LUMO gap.

The number of peaks in the differential conductance agrees well with that in the PDOS shown in Fig.~\ref{fig:PDOS}, as expected from the orbital projections. The brighter lines indicate higher differential conductance and arise when several states contribute at the same bias, either because they are spin-degenerate or because the broadening due to $|\Gamma|$ causes nearby resonances to overlap.

\subsection{Response to the pair potential}\label{sec:pairing}
\begin{figure}[t]
    \centering
    \includegraphics[width=0.4\textwidth]{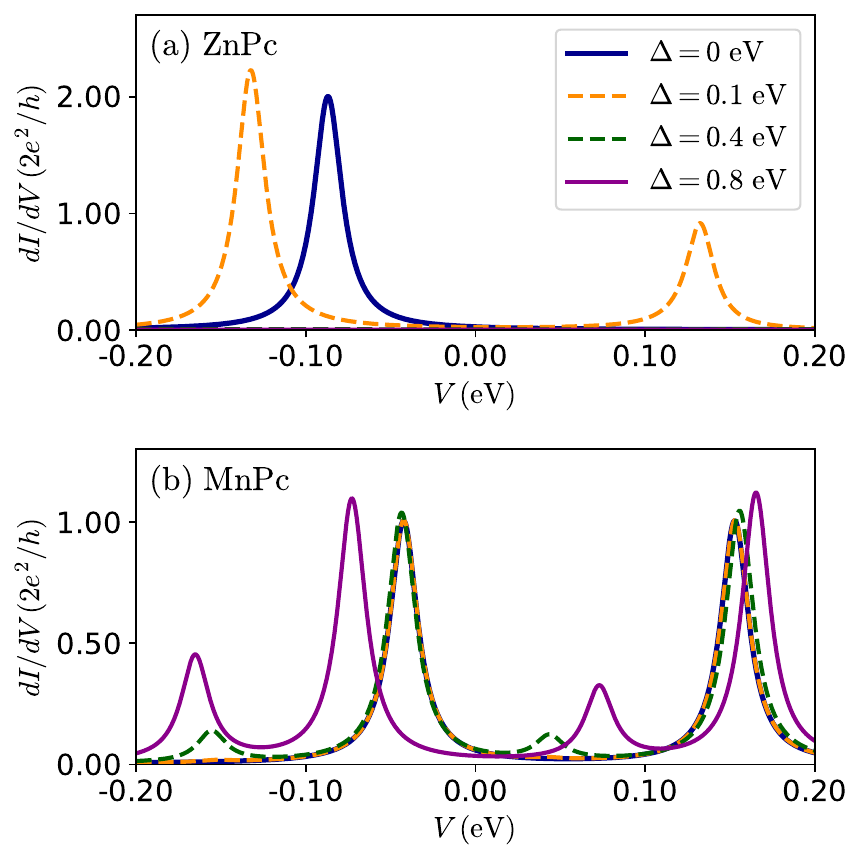}
    \caption{Differential conductance of the MPc molecules for different values of the pair potential $\Delta$. $|\Gamma|=0.01$ eV.}
    \label{fig:deltas}
\end{figure}

We next focus on ZnPc and MnPc to study how the energy levels shown in panels (a) and (d) of Fig.~\ref{fig:didv}, respectively, respond to the superconducting pair potential $\Delta$. For each molecule, we fix a chemical potential and restrict the bias voltage range to $\pm 0.2$ eV. Figure~\ref{fig:deltas} shows the resulting differential conductance for four representative values of $\Delta$. A minimal model helps us to understand the spectra in both panels. For a single orbital with spin-resolved energies $\varepsilon_\uparrow$ and $\varepsilon_\downarrow$, the $(\hat c_\uparrow,\hat c^\dagger_\downarrow)$ block of Eq.~\eqref{eq:hNambu} has the eigenvalues
\begin{equation}\label{eq:twolevel}
E_\pm=\frac{\varepsilon_\uparrow-\varepsilon_\downarrow}{2}\pm\sqrt{\left(\frac{\varepsilon_\uparrow+\varepsilon_\downarrow}{2}\right)^{2}+\Delta^{2}} .
\end{equation}
For a spin-degenerate level, $\varepsilon_\uparrow = \varepsilon_\downarrow = \varepsilon$, this gives $\pm\sqrt{\varepsilon^2+\Delta^2}$: the resonance is pushed away from the Fermi level. This is precisely the case for ZnPc, where the peaks remain outside the superconducting gap for each value of $\Delta$, and for sufficiently large values of \(\Delta\), they are pushed outside the bias range considered here. The hole partner peak that emerges when $\Delta \neq 0$ would therefore merge with the quasiparticle continuum of the superconductor. Now, for a spin-split level with exchange splitting $E_x=\varepsilon_\downarrow-\varepsilon_\uparrow\gg|\varepsilon_\uparrow|,\Delta$, the level near the Fermi energy shifts only by $\approx\Delta^2/E_x$. This is the case for MnPc, where the underlying spin-polarized electronic structure keeps the shift small, so the peaks remain as in-gap states. These results are therefore consistent with this level of theory, given that our single-particle description with a local pair potential does not include the exchange coupling between the molecular spin and the substrate quasiparticle continuum required for a full YSR description or Kondo physics~\cite{Franke2011, Bauer2013}.

\subsection{Tunneling rate and temperature}\label{sec:gammaT}

\begin{figure}[t]
    \centering
    \includegraphics[width=0.4\textwidth]{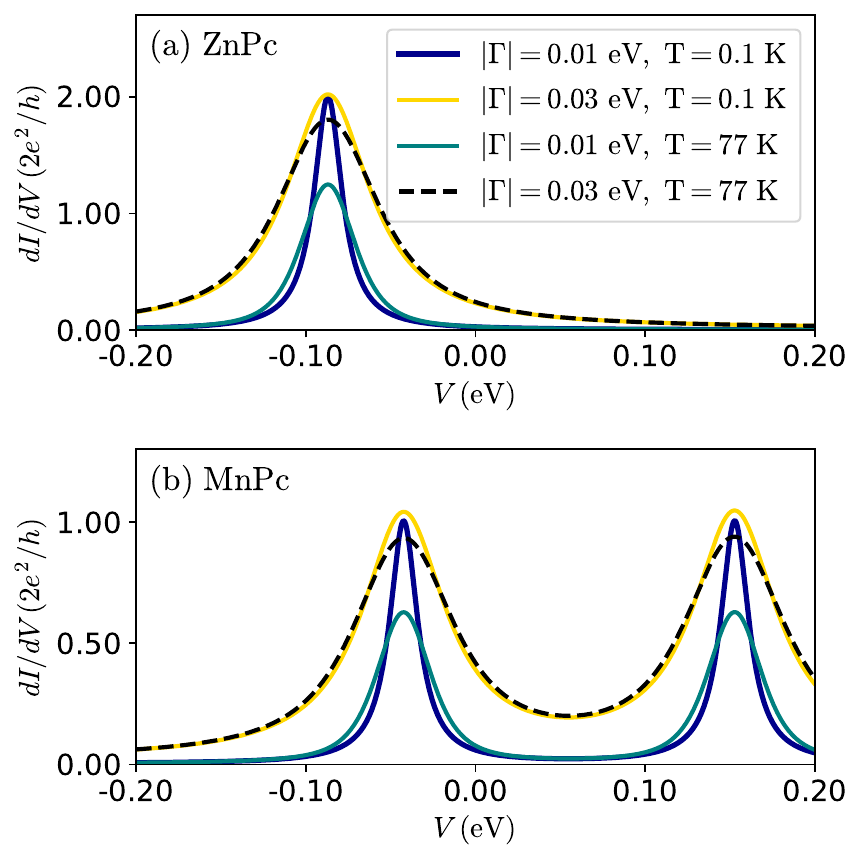}
    \caption{Differential conductance of the MPc molecules for different values of the tunneling rate $|\Gamma|$ and temperature $\mathrm{T}$. $\Delta=0$ eV.}
    \label{fig:gamma_temp}
\end{figure}

We now compare the effects of the tunneling rate $|\Gamma|$ and temperature $\mathrm{T}$ on transport in the two molecules considered above, at $\Delta=0$. In Fig.~\ref{fig:gamma_temp}, we show the differential conductance illustrating the effect of increasing either $|\Gamma|$ or $\mathrm{T}$. For reference, the blue curves for the two molecules are the same as those shown in Fig.~\ref{fig:deltas}. We observe that increasing the temperature ($\mathrm{T}=77$~K corresponding to typical liquid-nitrogen cooling) reduces the peak heights more strongly when the broadening due to tunneling is smaller.

Experimentally, STM measurements on individual phthalocyanines have been performed at $4.5~\mathrm{K}$ for MnPc on Pb(111)~\cite{Bauer2013} and at approximately $5~\mathrm{K}$ for ZnPc on NaCl/Cu(111) and NaCl/Au(111)~\cite{kaiser2023charge}. The tunneling strength depends strongly on the molecule–substrate contact. For example, \citet{Bauer2013} inferred a molecule–substrate hybridization of tens of meV by fitting the measured Shiba spectra of MnPc on Pb(111).

\subsection{Scanning-probe maps}\label{sec:maps}

Finally, we present the tunneling current as a function of tip position, for ZnPc and MnPc. For these STM maps in the case of isolated molecules, ORCA's \cite{neese_orca_2012} atom-centered basis is more convenient because it allows us to assign the tip coupling directly to orbitals on individual atoms as the tip scans across the molecule. In the plane-wave approach of Quantum ESPRESSO, the minimal Wannier basis used above would have to be extended to all atomic orbitals. Therefore, we performed DFT calculations for both molecules in the gas phase using ORCA, with the PBE functional and the def2-TZVP basis set~\cite{weigend2005balanced} for all atoms.

\begin{figure}[t]
    \centering
    \includegraphics[width=0.4\textwidth]{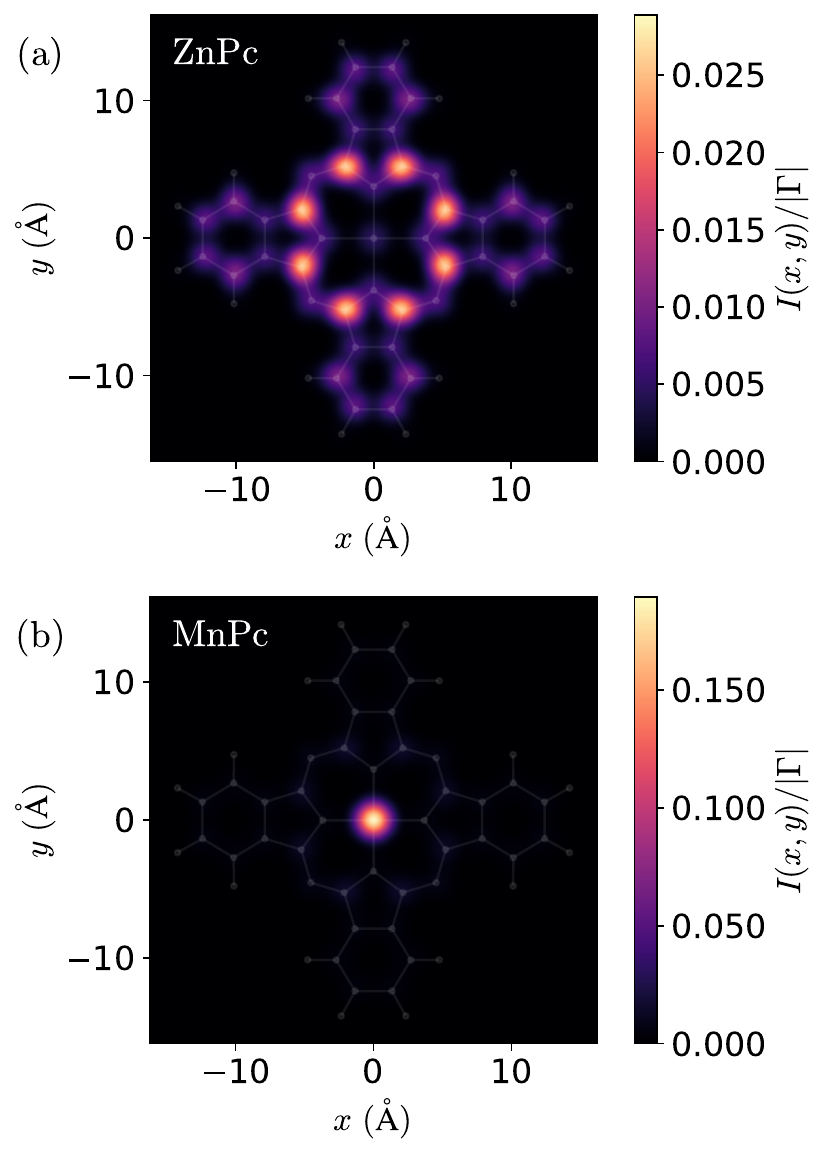}
    \caption{STM maps of two MPc molecules. Panels (a) ZnPc at $V=-87$ meV and (b) MnPc at $V=-42.4$ meV. Both voltage biases are measured relative to their respective chemical potentials. $|\Gamma|=0.05$ eV.}
    \label{fig:stm}
\end{figure}

As mentioned above, for STM maps, the coupling matrix $\Gamma_L$ is constructed at each tip position to account for the orbitals on atoms within the tip's interaction radius $r_{\mathrm{tip}}$. Further details on the construction of $\Gamma_L$ are given in Ref.~\cite{MorenoSegura2026}. Figure~\ref{fig:stm} shows the STM maps for ZnPc and MnPc. Here, we used $r_{\mathrm{tip}} = 1~\text{\AA}$ and $|\Gamma| = 0.05~\mathrm{eV}$. For each molecule, we set the bias to the voltage of the first conductance peak at negative bias. These peaks correspond to those shown in Fig.~\ref{fig:deltas} at $\Delta=0$. The brightest regions in the current maps are consistent with the dominant orbital contributions shown in Fig.~\ref{fig:PDOS}, even though the maps and the orbital projections are based on separate DFT calculations. 

\section{Conclusions}\label{sec:conclusion}

We have presented the NEGF theory behind the WannierSTM code. For a quadratic Hamiltonian with normal and anomalous terms and normal-metal electrodes in the wide-band limit, the Kadanoff-Baym equations admit a closed solution whose stationary limit is a Landauer-B\"uttiker formula resolved in the electron and hole channels of the electrodes. In the biorthogonal eigenbasis of the effective Hamiltonian, the energy integrals reduce to Matsubara sums that are evaluated in closed form in terms of digamma functions, so that the current at each bias point is obtained efficiently without numerical energy integration.

We demonstrated the use of our framework by studying four metal phthalocyanines: ZnPc, CoPc, FePc, and MnPc. We showed how the orbital character of their frontier states guides the selection of a reduced basis of maximally localized Wannier functions. This basis captures the frontier states obtained from first-principles calculations. For two representative molecules, ZnPc and MnPc, we further examined how the superconducting pairing potential, tunneling rate, and temperature affect their transport properties. We discussed how the low-energy resonances of MnPc remain nearly unaffected when superconductivity is modeled with a local pairing potential. Finally, we computed STM current maps whose spatial patterns are consistent with the dominant orbital contributions identified from first-principles calculations.

The present description is applicable to mean-field electronic structure, a local induced pair potential, and structureless normal electrodes. Natural extensions are a frequency-dependent superconducting substrate~\cite{Balatsky2006, MartinRodero2011}, which introduces the quasiparticle continuum for systematic Yu-Shiba-Rusinov description~\cite{Heinrich2018, RubioVerdu2021}, and electronic correlations in the molecule~\cite{Tuovinen2021, Tuovinen2023, Pavlyukh2024}. Since the closed solution~\eqref{eq:Glss} holds at all times, the same framework also gives access to time-resolved tunneling~\cite{Ridley2022, Ridley2026}. With the open-source implementation, we aim to provide the transport community with a practical tool that connects first-principles electronic structure to tunneling spectroscopy of magnet-superconductor hybrids.

\begin{acknowledgments}
We acknowledge the financial support of the Research Council of Finland through the Finnish Quantum Flagship project (359240, JYU) and the Jane and Aatos Erkko Foundation under Project EffQSim.
\end{acknowledgments}

\bibliography{refs}

\end{document}